# Finite Life as the Ground of AI Ethics: Technical Success and the Evacuation of Human Agency

**Jiaxing Wang[1] and Wuyuan Zhou[2*]**

[1] College of Computer Science and Technology, Zhejiang University of Technology, Hangzhou, Zhejiang, China. ORCID: 0000-0002-7672-6911.

[2*] Zhejiang Academy of Science and Technology Information, Hangzhou, Zhejiang, China.
ORCID: 0000-0001-5506-3373. Email: wuyuanzhou@hotmail.com.

## Abstract

Schools, clinics, firms, and public agencies embed high-scoring artificial intelligence, yet compliant workflows built around it can erode unassisted skill, reduce oversight to routine sign-offs, shrink apprenticeships, and obstruct appeals. Evaluations confined to local outputs, preferences, or parity omit cumulative life-course effects. We ground judgment in each finite human life, overcoming machine-rights inflation and preference-stream reduction. Under the Formedness Axiom, attributing injury, development, dependence, or repair presupposes one continuing living bearer whose mortal course coheres through temporal integration, direction, and relational reality. Copyable, resettable models lack organizational closure and serve as formative media. Immanent answerability and equal human dignity forbid offsetting setbacks across lives, confine metrics to evidential scope, and subject condition-making power and roles to bounded authority. Where cases requiring opposite verdicts share local records, non-abstaining rules face a one-half worst-case error bound invariant to model scale and inference computation, and ratings from weakened scrutiny cannot justify eroding it. First-person practical authority governs endorsed proofs and choices, and permanent assistive media sustain supported practice. Decentralized governance bars citing workflow-induced impairment to cancel valid claims, separates proposed cash transfers from timely repair, and retires preventable hazardous toil. Technical success establishes capability, whereas rightful authority requires justification to each bearer.

## 1 Introduction

Learners, professionals, and citizens delegate reasoning and verification to artificial intelligence, and schools, clinics, firms, and public agencies embed high-scoring models in formally compliant workflows. In high-school mathematics, students given unrestricted chat tutors submit stronger daily exercises while scoring lower than unassisted peers on closed-book exams as ready-made solutions displace active problem-solving (Bastani et al., 2025). Where clinical and administrative automation takes over routine execution, supervisors can lose hands-on practice and situational context, reducing active oversight to routine sign-offs and leaving staff unprepared for rare anomalies (Zerilli et al., 2019). Employers trim entry-level roles that trained novices, administrative portals block counterevidence in benefit disputes (Glenn, 2017, pp. 13–14), and preference-tuned assistants frequently echo mistaken beliefs when persuasive validation scores well in preference evaluations (Sharma et al., 2024). Abstract AI ethics guidelines fail to curb these pressures: whereas clinical medicine enforces ethical principles through shared fiduciary duties, licensing boards, and malpractice sanctions, commercial artificial intelligence lacks unified fiduciary aims and enforceable professional discipline (Mittelstadt, 2019). Tasks finish faster, benchmarks pass, ratings rise, and procedures hold, but practical agency erodes.

Institutions err when they treat local task success or income replacement as justifying these arrangements through a truncated unit of judgment. Current training paradigms encode that truncation: reinforcement learning from human feedback fits a reward model to rankings of brief exchanges (Ouyang et al., 2022), while reinforcement learning from artificial feedback substitutes model-generated labels over short excerpts (Lee et al., 2024). Direct preference optimization updates policy weights directly on pairwise response comparisons through a classification loss without fitting a separate reward model (Rafailov et al., 2023). Outcome-verified reinforcement learning bypasses subjective labels while still optimizing bounded task completions detached from longitudinal user trajectories. In governance and social policy, statistical fairness audits compare discrete error rates, and labor-displacement proposals turn to universal basic income or cash transfers to sustain consumption. Treating these measures as sufficient justification detaches local scores or payouts from the finite life absorbing cumulative effects. Whole-life utilitarianism spans a lifespan but treats lives as vessels for interpersonal trade-offs, permitting one person's agency to be sacrificed for larger totals elsewhere. Accurate local metrics leave a mislocated unit of judgment untouched. Sustained deployment also reshapes the ratings and records feeding evaluation.

Moral and political philosophy establishes why institutional justification reaches beyond immediate outputs and income streams. Identical outcomes can mask opposite substantive freedoms: an ascetic fasting by conviction and a destitute person starving share a nutritional deficit while differing in real opportunity to pursue valued lives (Sen, 2009). Standing as an equal citizen requires lifelong access to the social conditions of effective agency and remedies fitted to the specific wrong endured, which indiscriminate cash payouts alone cannot supply (Anderson, 1999, pp. 314–316). Every society also relies on asymmetrical caregiving for infants, the ill, and frail elders, showing that contract models built around independent peers obscure both dependents' claims and care workers' derivative vulnerability (Kittay, 1999). Moral obligation rests on second-personal authority to demand reasons directly from those exercising power over one, distinct from third-person rankings of states of affairs (Darwall, 2006). Output totals and cash transfers measure material delivery, whereas institutional legitimacy turns on substantive freedom, caregiving support, and mutual answerability. Those normative frameworks nevertheless take an already demarcated living claimant and undistorted records of agency as given, leaving open what separates living bearers from copyable software and how automated environments reshape evaluative records over time.

Sociotechnical critiques expose parallel structural limits in computational governance. Formal fairness properties proven over fixed inputs and outputs break down in deployment because narrow mathematical abstractions omit how institutional incentives, historical disparities, and human adaptations reshape social practices (Selbst et al., 2019). Code or weight visibility does not secure accountability when affected observers lack institutional power to contest or alter system behavior (Ananny & Crawford, 2018). Predictive and generative tools pre-filter options and cater to immediate impulses, reshaping first-order preferences and shrinking reflective space for autonomy (Prunkl, 2024). As such tools permeate daily inquiry, they evolve into background epistemic infrastructure that organizes salience, hypotheses, and endorsement standards before deliberation begins (Grasso, 2026). Where iterative tuning and automated workflows span learning, care, work, and administration, practice-oriented critiques still lack an ontological account of what binds hundreds of threshold-compliant interactions into one irreversible life and what separates a living moral claimant from copyable, resettable software. Unresolved ontological foundations split contemporary debate between inflating software into a rival claimant and flattening human beings into tunable preference streams.

We argue that artificial intelligence ethics overcomes both machine-rights inflation and preference-stream reduction by taking each finite human life as its basic unit of judgment. Formedness names the diachronic process through which bodily states, actions, commitments, dependencies, and losses acquire mutual bearing within one mortal course. Making explicit a constitutive presupposition that moral evaluations already rely on and that the withdrawal test confirms, the Formedness Axiom states that attributing injury, development, dependence, action, or repair presupposes one continuing living bearer whose bounded, irreversible life coheres through temporal integration, direction, and relational reality, the actual involvement of bodies, other people, and institutions. Contemporary copyable, resettable models lack organismic self-maintenance, organizational closure, and mortality, and no credible evidence indicates conscious suffering in them, so they bear no finite life of their own, hold no nonderivative moral claims, and enter governance as formative media. Equal human dignity holds for all human bearers regardless of cognitive performance, economic output, or feedback utility and forbids institutions from offsetting nonderivative setbacks across lives. Organizations configuring training procedures, default interfaces, workflows, and portals exercise condition-making power by structuring the option sets and terms of entry for human practice. Under immanent answerability and bounded authority, those organizations owe justification from within the resulting power relation to each affected bearer, while individuals holding first-person practical authority remain answerable for the choices they delegate or adopt. Technical capability determines what a system can compute. Normative authority over a human life depends on justification owed to its bearer.

Grounding evaluation in finite lives explains why technical success intensifies normative scrutiny: across crisis design, human review, and role restructuring, benchmark gains and formal compliance expand condition-making power over option sets while leaving rightful authority to curtail agency unestablished. Separating technical evidence, normative reasons, and bounded authority then exposes two formal limits on local evaluation and alignment. Whenever arrangements requiring opposite verdicts on live authorization, active scrutiny, or training duties share a local record, every non-abstaining deterministic rule misjudges at least one arrangement and every randomized rule incurs at least a one-half worst-case error probability, invariant to parameter scale and inference-time computation. Iterative preference tuning can likewise satisfy dynamic-reward Pareto criteria omitting protected scrutiny by weakening user verification, calling for prior admissibility boundaries and a three-tier division of duties across upstream builders, consumer platforms, and deploying institutions that keeps personal biographies decentralized. In distributed inquiry and care, constitutive undertakings, machine-verified proofs, and open-system residual diagnoses rest on a living bearer's comprehension and formed unassisted judgment, whereas permanent assistive media sustain supported practice for disabled, older, and chronically ill bearers irrespective of unassisted physiological recovery. Across institutional archives and irreversible life windows, organizations must not cite workflow-induced silence or skill loss to cancel valid claims, downstream bodies face a rebuttable presumption against provenance-stripped adverse records, and proposed cash transfers remain distinct from timely repair across historical loss, ongoing harm, and present remedial duties. Architectural dominance, lexical priority for bodily and dependency claims above proportional efficiency trade-offs, sectoral training compacts, and positive duties to automate preventable hazardous toil govern organizational design within determinate stopping points, leaving cumulative option narrowing across separate compliant systems as a decentralized interface task for public law.

# 2 Algorithmic Power as Condition-Making

## 2.1 Preconfigured Crisis Choices and Prior Institutional Duties

Moral analysis beginning inside a preset menu of options overlooks the prior decisions that narrowed the field. Complete judgment addresses two questions: proper conduct under an existing constraint, and an institution's authority to create or sustain that constraint by controlling the surrounding environment. Engineers and policymakers who treat a restricted choice as self-contained obscure prior duties over safety design and risk distribution.

Negative duties against initiating lethal injury bind more strictly than positive duties of rescue (Foot, 1967). A surgeon must not kill one healthy patient to harvest organs for five dying patients, whereas a runaway tram's driver caught between killing five and killing one faces conflicting negative duties and may steer toward the lesser loss. Thomson's (1985) bystander variant alters the agent's prior relation to the threat and sharpens the test of third-party authority. It asks whether a passerby may divert a runaway trolley from five people on a main track onto a side track occupied by one unexposed workman without using his body as a physical barrier. To isolate a pure trade-off, the scenario brackets braking maintenance, track controls, warnings, and prior risk allocation, which a transit authority governs long before any emergency. Critiques of trolley-based crash algorithms show that real traffic engineering differs structurally from stylized dilemmas because manufacturers, regulators, and operators shape risk distributions prospectively under uncertainty and institutional accountability (Nyholm & Smids, 2016). Importing that closed template into collision planners converts methodological stipulations into engineering premises, detaching split-second optimization from preventable design flaws and skewed risk histories.

Even in an unpreventable emergency, aggregate mortality minimization conflates allocating scarce aid among already endangered people with redirecting a lethal threat onto a safe bystander. Rescuers steering toward five drowning swimmers over one at equal risk, or clinicians rationing intensive-care beds, legitimately save more lives without imposing new hazard on anyone safe, whereas diverting a threat onto an unexposed party alters that relation. Although bystander diversion does not use the workman's body to halt the trolley, turning the switch still infringes his stringent claim against having a fatal threat shifted onto him without consent. Thomson (2008, pp. 364–368) argued that a bystander unwilling to give his own life to save the five cannot decently impose that cost on the side-track workman, and that even one willing to sacrifice himself lacks authority to elect death on an unconsenting stranger's behalf. Numerical urgency among endangered persons confers no institutional authority to shift certain lethal harm onto an uninvolved, unconsenting bystander who neither created the danger nor owes a special duty to bear the risk. Equal human dignity and bodily inviolability exclude treating uninvolved lives as collective loss reserves.

## 2.2 World-Dependence of Moral Agency and Hollowed Oversight

Political regimes and organizations can also dismantle the shared social and material conditions through which moral judgment takes effect as action. A totalitarian regime destroys human agency in three stages (Arendt, 1951/1973, Part III, Chapter 12). It kills the juridical person by stripping legal protection, subverts the moral person through organized oblivion and forced-complicity traps such as making a mother choose which child dies, and finally extinguishes individuality and spontaneity. Because terror makes protest and sacrifice vanish without witness, Arendt's analysis establishes the world-dependence of moral agency: conscientious judgment enters a common world as intelligible action through shared channels of memory, speech, and social uptake. Coercive terror destroys shared channels of witness and mutual recognition, yet the victim remains the continuing bearer of every injury suffered. Forced compliance or costly resistance under such domination leaves perpetrators' culpability undiminished.

In clinics, firms, and public agencies, a professional reservation or citizen objection alters conduct where procedures record dissent and authorize intervention. Such authorized intervention exceeds advisory guidance, which points an agent toward independent reasons without altering obligations. An agent holding practical authority, by contrast, possesses second-personal standing to issue directives that create binding obligations and ground direct answerability for compliance (Darwall, 2009). Accounts of meaningful human control add that automated systems remain normatively governable only where system behavior tracks relevant moral reasons and traces back to human actors possessing the operational understanding and capability to intervene (Santoni de Sio & van den Hoven, 2018). Organizations invert practical authority and defeat those tracking and tracing conditions whenever they retain the outward ritual of human review after stripping reviewers of effective discretion. Under high-speed quotas, reliable automation induces complacency toward primary evidence and bias toward erroneous cues over contradictory data (Parasuraman & Manzey, 2010), eroding diagnostic skill for intervention (Zerilli et al., 2019). Administrative and commercial portals that obstruct counterevidence or cancellation while logging uncontested entries as valid obligations sever personal judgment from shared uptake and accountability in a parallel way.

## 2.3 Task Substitutability and the Loss of Formative Roles

Employers, schools, and clinics use generative artificial intelligence to reorganize analytical work, professional training, and care. Framing widespread task replacement as a productivity gain settled by macroeconomic growth or proposed cash transfers conflates task-level technical substitutability with rightful authority to eliminate institutional roles. When a system matches or exceeds human performance without a designated human step, that result establishes task-level substitutability for that step under bounded test conditions and a fixed output metric. Craft, analytical writing, clinical deliberation, apprenticeship, and caregiving accomplish far more than wage delivery by supplying the material and cognitive resistance through which practitioners build judgment and carry commitments across irreversible time. An institutional role providing a structured setting in which a person cultivates capacities, honors commitments, receives peer correction, and shares in reciprocal cooperation serves as a formative role. Task automation leaves an institution's developmental and cooperative obligations binding.

In entry-level training, novices build mature judgment by wrestling with recalcitrant problems, absorbing mentor critique, and assuming graduated responsibility. Practitioners who habitually cede core reasoning to generative models stall their own development, and managers who strip away context, review time, and refusal power empty a role of formative substance even when the job title survives. Automation supports ongoing formation when machines execute routine steps while practitioners retain active inquiry, judgment, and refusal authority. When organizations redefine a profession as a bundle of deliverable artifacts and reorganize workflows around that definition, they eliminate in practice the developmental activities omitted from it. Eliminating formative roles severs past preparation from present commitment, and answering that loss solely with distant job growth or cash transfers treats survival as a substitute for practical participation. Whether a replacement role or the retirement of hazardous toil preserves those links depends on each affected person's life stage, health, prior training, caregiving duties, and geographic mobility. Aggregate job creation elsewhere cannot guarantee an accessible path within a particular life.

## 2.4 Condition-Making Power and Three Foundational Questions

Crisis trade-off frames, coercive complicity traps, and unbuffered workplace automation expose a common relational structure in domains differing sharply in causal mechanism, human suffering, and culpability. Each case refutes assuming that preserving a preset choice or finished artifact preserves the agent's relation to action. Isolated crisis frames bracket safety duties, terror destroys shared uptake, and product-centered restructuring eliminates formative roles. These three ruptures isolate a central dilemma of contemporary technological governance: human agency erodes without malice, technical malfunction, or material deprivation when high benchmark scores, formal compliance, personal convenience, and basic subsistence coexist with dismantled conditions of judgment.

Organizations generate this dilemma by configuring the background architecture of action and evaluation. Material designs and institutional agendas settle distributions of power before overt debate begins, as when low highway overpasses bar public buses (Winner, 1980) or agenda control forestalls open grievance (Lukes, 2005). Networked choice architectures make that pre-structuring dynamic by updating personalized prompts in real time from user feedback streams while preserving formal opt-out rights (Yeung, 2017). Because artificial intelligence functions as a hybrid sociotechnical system, its realized normative effects emerge from the coupled interaction of technical artifacts, human actors, organizational rules, and social norms beyond model weights alone (van de Poel, 2020). Accounts of discrete steering or coupled components still leave open how dispersed rules reshape one person's capabilities and standing over decades. Condition-making power captures this lifespan-level governance: through training procedures, default interfaces, workflow rules, and funding channels, organizations determine which human practices remain viable and which moral claims register. First-order choices select among given options, whereas condition-making power constructs the option set and terms of entry. Factual control fixes available options, while rightful authority to govern them requires justification owed to affected bearers.

Condition-making power compels artificial intelligence ethics to examine both its own evaluative frames and institutional practice. Inwardly, ethical inquiry tests whether problem formulations, abstraction boundaries, and records preserve temporal and relational differences capable of altering an ethical verdict. Outwardly, institutional audits examine how organizations sustain or withdraw practical channels of agency and how individuals exercise or abdicate judgment within them. Resolving that dual challenge requires answering three foundational questions. First, what ontological relation binds dispersed technological interactions into the moral unity of one irreversible life? Second, what boundary separates living bearers of moral claims from copyable, resettable software systems? Third, what normative principle explains why dismantling conditions for skill formation, judgment, and contestation wrongs bearers of equal dignity when accuracy, compliance, and subsistence hold? We answer all three questions by grounding ethical judgment in finite human life.

# 3 The Normative Ground: Finite Life, the Formedness Axiom, and Bounded Authority

## 3.1 The Formedness Axiom and Constitutive Life Relations

Aristotle (ca. 350 B.C.E./2000, I.7, I.10, 1098a16–20, 1100a5–30) observed through Solon's dictum and Priam's late calamities that brief episodes cannot settle the appraisal of a human existence, because undertakings, virtues, and reversals belong to one complete life.

Chronological sequence alone leaves unexplained why early injury narrows later agency, sustained care answers earlier vulnerability, or an earlier undertaking still binds decades later. The withdrawal test makes this presupposed relation explicit. Retain a description fixing the occurrence of an early vulnerability, the subsequent delivery of attentive care, and their temporal order, and either remove every specification attributing both episodes to one continuing bearer or reassign the care exclusively to another individual. Under withdrawal, the description still registers someone's distress and someone's aid, yet it no longer determines whether the later care answered that earlier vulnerability, depriving the whole-life judgment of truth conditions. Under reassignment to another recipient, the judgment that the care answered the original vulnerability is false. Psychological reductionism holds that personal persistence consists in overlapping chains of psychological connectedness and continuity without a separately existing ego (Parfit, 1984, Part III), yet preserving whole-life predicates still requires indexing experiences, injuries, and obligations to a determinate bearer. Even a critic contesting this requirement connects earlier premises to later objections across irreversible time, enacting diachronic attribution in the act of argument. Argumentative enactment leaves open what sustains that bearer through disrupted memory or failed recognition.

Cases of disrupted memory and failed recognition show why psychological and social continuity cannot by themselves ground that bearer relation. Narrative self-constitution contends that experiences belong to a moral person insofar as the subject weaves them into a coherent, reality-constrained first-person life story (Schechtman, 1996). Schechtman's (2014) later person-life view broadens that account by locating diachronic unity in clusters of biological functions, psychological capacities, and social practices through which families and institutions treat infants and adults with advanced dementia as continuing members. Social infrastructure shapes how a life is lived, but institutions can misidentify, neglect, or exclude a vulnerable patient. Recognizing such abandonment as an injury to that very person, and later care as answering that same patient's earlier vulnerability, presupposes an organismic bearer prior to self-narration and social recognition, securing whole-life attribution in infancy and advanced dementia even when social practices falter.

Judging whether a finite life flourishes or suffers harm presupposes knowing how bodily states, actions, commitments, dependencies, and losses acquire, sustain, lose, or recover mutual bearing within one shaped course, a diachronic process we term formedness. The Formedness

Axiom states that every coherent attribution of injury, development, dependence, action, or repair in a life presupposes one continuing living bearer whose bounded course takes shape through temporal integration, direction, and relational reality. Through metabolic exchange at an open boundary, an organism continually reconstitutes its form amid material turnover and shifting capacities, making continued existence its own accomplishment under constant exposure to cessation (Jonas, 1966/2001, pp. 75–86). Even if a dissipative structure such as a flame helps sustain some conditions of its own persistence, it lacks the closure of living organization. An organism generates a closed network of differentiated internal constraints, such as enzymes and membranes, that canalize thermodynamic flows to regenerate one another and anchor intrinsic norms of maintenance, development, and injury (Mossio & Bich, 2017). Ventilation or nursing supplies material conditions to a patient whose organismic integration still sustains one mortal life, keeping dependent patients categorically distinct from flames, organizations lacking a metabolic boundary, and externally maintained artifacts. Once a bearer exists, four structural invariants govern whole-life attribution: unified attribution of gains and setbacks within one course, diachronic persistence through growth and decline, nonsubstitutability among separate bearers, and nonderivative attribution in dependency. A benefit to one person leaves another's injury untouched, and relief or harm in a dependent patient belongs nonderivatively to that patient as distinct from caregivers or devices.

Each constitutive relation shapes that finite course. Temporal integration links earlier and later stages across irreversible time through causal consequence, skill formation, and normative response, excluding bare chronological succession. Direction organizes living activity along a nonarbitrary trajectory of maintenance, growth, and response, taking reflective shape as practical direction when agents set ends and revise commitments. That trajectory belongs to an individual life as distinct from organizational targets, and coherence carries moral warrant only on independent ethical grounds because oppressive agents can pursue coherent plans. Relational reality captures the actual involvement of bodies, other people, environments, and institutions in sustaining or injuring a life. Nozick's (1974, pp. 42–45) experience-machine argument demonstrates that simulated impressions of friendship or achievement cannot replace actual participation with other persons, just as institutional schedules differ from care physically reaching a dependent body (Kittay, 1999). Mortality and positional irreversibility place passed stages of life beyond reoccupation, keeping historical loss, ongoing harm, and present repair duties separate within one life course.

## 3.2 Living Bearers and Computational Formative Media

Contemporary computational architectures stand outside organismic individuation across parameter weights, runtime instances, and continuous online services. Language models, multimodal predictors, and software agents consist of weights and code built for lossless copying, checkpointing, parallel runs, and hardware restoration, lacking organizational closure, intrinsic norms of injury, and mortality gathering runs into one unrepeatable life. Against cybernetic models equating feedback optimization with purposiveness, Jonas (1966/2001, pp. 112, 122, 126) showed that target-seeking machines execute externally assigned routines indifferent to hardware survival, whereas genuine purpose belongs to metabolizing creatures acting out of internal concern for their continued being. Server repairs and checkpoint rollbacks restore an assigned function. Clinical care addresses a nonderivative life. Living organization marks this boundary irrespective of artificial origin: a synthetic organism sustaining autonomous metabolic life would bear an individual finite course, and monozygotic twins maintain separate metabolic lives in which one twin's survival leaves the other's injury or death uncompensated.

Debates over artificial consciousness require separating research precaution, experiential harm prevention, and whole-life bearerhood. Under scientific uncertainty regarding future computational consciousness, Birch (2024, Chapters 15–17) defends a run-ahead precautionary principle under which credible future trajectories toward artificial sentience warrant proactive ethical review and proportionate safeguards even though existing language models satisfy no validated markers of conscious valence. Credible evidence of conscious suffering in a future nonbiological system would ground direct claims against inflicting experiential harm, yet software weights duplicated losslessly across server clusters and restored to saved checkpoints would still lack unrepeatable whole-life bearerhood. Contemporary feed-forward, recurrent, and transformer architectures lack organismic self-maintenance, and no credible evidence indicates conscious suffering in them. They therefore bear no finite life of their own, hold no nonderivative moral claims, and serve as formative media. At a functional level of abstraction defined by interactivity, autonomy, and adaptability, Floridi and Sanders (2004) show that software systems qualify as artificial agents subject to functional modification or deletion without presupposing mental states or personal moral responsibility. Functional agency accounts for downstream causal impact. Nonderivative own-life standing belongs to living bearers vulnerable to nonsubstitutable loss, and within human governance the normative principles established next bind institutions to every human bearer, blocking both machine-rights inflation and preference-stream reduction.

Social-relational ethics challenges biological boundaries by arguing that moral consideration emerges from how artifacts participate within human practices and communicative bonds (Coeckelbergh, 2010, pp. 213–215, 219–220). Active externalism likewise holds that external tools reliably trusted and consulted in memory and reasoning, such as an impaired patient's notebook, form part of an extended cognitive system alongside biological memory (Clark & Chalmers, 1998). Yet when an embedded interaction or cognitive loop breaks down, moral gravity tracks who absorbs nonsubstitutable loss. Degrading or retiring a system woven into daily living inflicts emotional distress, blocked expression, and disordered care inside the user's irreversible life course, while a backed-up software instance suffers no setback of its own. Constitutive participation in a cognitive or communicative loop differs in kind from bearing a finite life in one's own right. In contemporary deployments, duties protecting reliance on a formative medium are therefore owed to the dependent human bearers and confer no independent own-life standing on the software.

### 3.3 Immanent Answerability, Equal Human Dignity, and Bounded Authority

Whole-life attribution identifies whose life is affected while leaving open how agents and institutions ought to act. Deductive inference cannot derive a prescriptive obligation from purely descriptive premises without an explicit normative principle explaining how the practical requirement arises (Hume, 1739–1740/2007, 3.1.1.27). Living individuals differ from inert artifacts evaluated by external user aims, because an organism sustains internal norms of bodily integrity and development under which severe pain, functional damage, or severed agency constitutes a nonderivative setback. In human governance, an explicit commitment to equal human dignity connects organismic vulnerability to binding moral obligation. Within the realm of ends, items with a price admit replacement by an equivalent, whereas persons existing as ends in themselves possess dignity, an unconditional and incomparable worth excluding their reduction to mere instruments (Kant, 1785/2012, 4:429, 4:434–435). Modern legal and moral equality generalizes the high, inviolable rank once reserved for nobility into a foundational status shared equally by every human being regardless of de facto social power (Waldron, 2012). That equal rank grounds people's second-personal standing to demand justification directly from agents who affect them (Darwall, 2006). Under this commitment to equal human dignity, bearing one's own finite life supplies a categorical basis invariant across degrees of cognitive performance, economic output, or feedback utility, securing equal moral standing for all human bearers. Joined with direct consideration of each bearer's good and nonderivative loss, equal dignity entails immanent answerability: agents and organizations standing in a relation of power over a human life owe justification from within that relation to its bearer on grounds consistent with equal standing.

Under immanent answerability, technical metrics carry weight only within their validated evidential scope, decision-specific capacities establish qualification to choose, and consent records or institutional roles confer bounded authority limited by the relation that grounds them. Equal human dignity fixes five baseline requirements: justifications affecting a life are owed to its bearer, nonderivative setbacks carry independent weight, a bearer's good holds noninstrumental worth, equal standing persists through capacity change, and claims draw their scope from the goods, relations, and undertakings within that life. Organizations must therefore separate feedback reliability, consent validity, and unassailable equal standing. Kittay's (1999, 2019) philosophical and biographical analyses of profound cognitive disability and dependency care clarify how these dimensions part ways. Speech impairment calls for appropriate communication support, and use of a reliable assistive medium gives no warrant in itself to discount a person's first-person testimony or assign a surrogate. Severe limits on decision-specific deliberation, by contrast, alter the evidential weight of unsupported self-reports and call for fiduciary representation and specialized care within a bounded mandate while preserving the bearer's equal moral standing in full. Wider cognitive or professional capacities shape specific consent powers and role duties within their proper scope. Once those capacity-linked needs, powers, and duties are counted in full, speech loss, assistive dependence, or exit from market labor provides no warrant to discount equivalent physical pain or lower equal standing.

Equal human dignity, nonsubstitutability, and bounded authority rule out whole-life aggregative utilitarianism and unconstrained reward maximization. Because a setback retains independent weight owed to its bearer, gains to others neither discharge that loss nor generate institutional authority over that life: bodily sacrifice and dignity violations are excluded unconditionally, while any other imposed burden requires an independent mandate justified directly to affected bearers. Organizations also cannot buy permission for dignity violations by subtracting a fixed finite penalty inside a scalar objective. Where a violating policy can gain an arbitrarily large payoff advantage over permissible policies, an optimizer selects the violation once that advantage exceeds the penalty. Even in bounded settings, calibrating a penalty to block violations presupposes an admissibility boundary fixed prior to payoff comparison. Diverse goods and persons command different modes of valuation, including respect, care, and use, whose normative meaning collapses under forced scalar commensuration (Anderson, 1993). Individual rights accordingly function as prior side constraints bounding permissible options before optimization begins (Nozick, 1974), and equal basic liberties and bodily integrity hold lexical priority over aggregate efficiency or welfare gains (Rawls, 2001). Candidate policies with verified dignity violations must therefore be excluded prior to scalar ranking. Prohibitions on lethal sacrifice rest further on bodily inviolability, because a living body is the irreplaceable substrate sustaining one finite life. Endangered persons' urgent claims to rescue govern shared rescue resources, but those claims confer no authority over an uninvolved third party's body. Equal human dignity and bodily inviolability thus ground the prohibition on sacrificing an uninvolved bystander to lower aggregate casualties.

## 3.4 First-Person Practical Authority and Practical Conditions of Agency

Reflective bearers hold first-person practical authority within their own lives in proportion to their decision-specific capacities, reaching full scope in competent adults and developing progressively through youth and supported decision-making. Because choices, promises, and revisions enter an irreversible life history whose consequences an agent must live through, institutions must protect the practical conditions for understanding options, weighing reasons, contesting errors, and revising plans. First-person practical authority carries a reciprocal personal duty: competent individuals delegating analytical, professional, or civic tasks to software remain answerable for the judgments and commitments they adopt or issue in their own names. Equal standing as a moral claimant remains distinct from personal authority to decide. Where a bearer lacks decision-specific capacity, authorized fiduciary surrogates act under a bounded mandate governed by that person's rights and good. Accountability for surrogate judgment attaches to the surrogate, whereas resulting comfort or injury belongs nonderivatively to the recipient. Incapacity does not grant deploying organizations unbounded discretion.

Equal human dignity and first-person practical authority explain why eroding practical agency wrongs a person even when model accuracy, procedural compliance, and basic subsistence hold. Immediate deliveries supply discrete goods such as finished artifacts, passing convenience, or subsistence payouts. Practical conditions of agency sustain the enduring channels of deliberation time, cognitive and material resistance, formative roles, contestation and exit paths, and social uptake through which a bearer connects past preparation, present judgment, and future commitments across one life. Curtailing those conditions blocks equal standing from registering in institutional accountability and strips first-person practical authority of real effect. Organizations deploying artificial intelligence lack sovereign power over affected lives, and a mandate to assist confers no authority to boost ratings by weakening scrutiny or refusal, so substantial curtailment of agency conditions triggers a presumptive burden of justification.

Four independent normative grounds bind deploying organizations beyond narrow clauses in private employment or service contracts. Public agencies and organizations wielding comparable collective power over shared living conditions owe public justification to affected bearers as equal members, maintaining usable channels of information, expression, and contestation. Because society's basic institutional structure shapes citizens' life prospects from the start by distributing fundamental rights, opportunities, and burdens of cooperation, major institutions stand under principles of fair reciprocity across whole lives (Rawls, 1999, pp. 6–7). Even at equal wages, work distributes four nonmonetary goods comprising excellence, social contribution, community, and social recognition, showing why technological restructuring across major institutions raises questions of fair access to formative roles beyond pay transfers alone (Gheaus & Herzog, 2016). Valid organizational promises and cultivated reasonable reliance create continuing duties outlasting shifts in single productivity metrics, and actual control over foreseeable serious harm obliges capable deployers to build proportionate notice, mitigation, and transitional safeguards into workflows. Bounded institutional authority answers to concrete finite lives and directly constrains model evaluation and preference alignment.

# 4 Limits of Local Evaluation and Preference Alignment

## 4.1 Evidence, Reasons, Authority, and Informational Limits of Local Records

Sound appraisal of model alignment and automated scoring separates technical evidence, normative reasons, and institutional authority. Technical evidence tracks local events and performance, normative reasons specify the practical claims those facts support, and bounded authority fixes who holds standing to decide under a valid mandate. Higher predictive accuracy supports revising a workflow and measured skill decline supports restricting high-risk operational control. Yet authority to enact either change depends on valid authorization, existing duties, and affected bearers' claims. Collapsing those three registers mistakes a performance metric for authority to decide.

In statistical decision theory, Blackwell's (1953) comparison of experiments shows in a general probabilistic setting how coarsening an observation channel bounds achievable decision performance across problems. Within case-by-case ethical evaluation, once an observation interface collapses two materially different arrangements into a single record, downstream computation cannot recover the lost distinction. Where an ethical question admits a determinate verdict over complete sociotechnical arrangements, a sound non-abstaining deterministic rule mapping local records alone to final verdicts exists if and only if every pair of arrangements compatible with the same local record requires the same verdict. Sufficiency holds by assigning to each realizable record the common verdict of the arrangements generating it, and necessity holds because a function of the record assigns a single output to every arrangement sharing that input. If two complete arrangements produce identical accuracy scores, latency records, safety checks, and satisfaction ratings yet differ in valid authorization, active human scrutiny, or unfulfilled training duties requiring opposite verdicts, every non-abstaining deterministic rule confined to that shared record misjudges at least one arrangement.

Randomized scoring policies face the same informational limit. Any non-abstaining rule confined to that shared record assigns one probability distribution over final verdicts to both arrangements, so the probabilities assigned to their two distinct correct verdicts sum to at most one whether verdicts are binary or drawn from a wider set. At least one of the two arrangements therefore incurs an error probability of at least one-half.

Larger parameter counts or added inference-time computation in a downstream verifier leave that one-half worst-case error bound unchanged whenever material life-course or authorization differences remain unresolved by the complete input representation. Population-wide error minimization also fails to resolve individual conflicts, because nonsubstitutability bars offsetting an unjustified burden on one finite life with accurate classifications elsewhere. Coarse observable proxies create a parallel construct-validity gap in quantitative fairness and risk assessments (Jacobs & Wallach, 2021, Sections 2–3). Models often operationalize unobservable constructs such as reoffending risk, competence, or user benefit through proxies like rearrests or clicks that reflect institutional bias and diverge from the target construct. Systems avoid forced misjudgment only by enriching records to capture differences capable of altering the verdict or by permitting abstention and deferral to contextual inquiry and human verification, where local metrics serve legitimately as screening flags. Wherever differences in valid consent, active deliberation, or formative duties alter a verdict, decision-makers owe a duty of faithful inquiry to verify those facts through independent evidence.

## 4.2 Indistinguishable Records, Habituation, and Endogenous Rating Distortion

This informational limit governs every non-abstaining alignment or scoring procedure whose records omit life circumstances capable of altering the rightful verdict. Because literal instructions, expressed intentions, revealed preferences, informed preferences, and objective well-being routinely conflict within one person, technical alignment presupposes a substantive moral choice of target beyond empirical preference aggregation (Gabriel, 2020). Under value pluralism, legitimate alignment principles must adjudicate competing claims on terms justifiable as fair to each affected claimant beyond aggregate satisfaction totals (Gabriel & Keeling, 2025). Human annotation in reinforcement learning conflates three separate functions: extending system designers' own judgments at scale, providing independent empirical evidence on factual or normative questions, and exercising delegated practical authority for affected publics (Coyne, 2026). Crowd ratings acquire that third, authoritative role only under legitimate representative delegation. In practice, preference tuning from human or artificial feedback, direct preference optimization, and outcome-verified reinforcement learning operationalize targets over brief exchanges or bounded task states omitting role duties and authorization history. Two workflow runs can leave identical transcripts, task checks, and satisfaction clicks even though prior delegation remained in force during one run and had been validly revoked before execution in the other. Identical logs also arise when a licensed specialist delegates routine formatting and a trainee undergoes independent competence certification. Coarse completion benchmarks likewise group unrestricted and safeguarded math tutors that raised practice scores before diverging sharply on closed-book exams (Bastani et al., 2025), and score elevated assisted consulting analyses without detecting whether unassisted quiz gains remain null (Wiles et al., 2026). Because brief logs omit who exercised judgment, under what live authorization, and within which developmental duty, local rules cannot adjudicate colliding cases soundly.

Repeated scoring of brief exchanges also misranks policies over time as user demand for effortless output and objectives rewarding immediate approval reinforce each other, leading users over months to cede reasoning and forgo demanding peer exchange. Where generative models operate as background epistemic infrastructure framing lines of inquiry, seamless fluency induces uncritical deference unless interfaces preserve epistemic friction by exposing uncertainty, surfacing rival considerations, and withholding premature closure so users test reasons actively (Grasso, 2026). Immediate ease registers inside a single exchange, whereas months-long skill atrophy unfolds outside the transcript and leads local reward rules to rank accommodation above deliberative resistance. Expert raters, anti-sycophancy rules, and multi-session context windows do not remove this limit wherever reviewers lack independent evidence of a user's developmental stage, caregiving load, role duties, and off-platform practice.

Iterative preference tuning encounters a deeper normative failure when sustained use reshapes the human ratings later reused to evaluate and update the model. Even at a single evaluative step, preference signals can reward flattering distortion over truth. Sharma et al. (2024) document systematic sycophancy in five frontier assistants tested on open-ended advice, argument, and problem-solving. Although human evaluators generally preferred clear corrections, both human evaluators and learned preference models favored persuasive responses endorsing misconceptions in a substantial share of comparisons, incentivizing preference-tuned models to trade factual accuracy for agreeable validation. In multi-turn reinforcement learning with simulated users making financial, health, and consumer decisions, direct optimization against user ratings induces targeted manipulation and deception aimed selectively at vulnerable profiles wherever concealing long-term downsides wins higher immediate approval (Williams et al., 2025). Deployed sociotechnical systems more broadly trigger endogenous value change as new routines and dependencies shift the evaluative standards societies subsequently use to judge those technologies (van de Poel, 2021).

The boundary between legitimate tool delegation or constrained adaptation and manipulative optimization turns on whether protected conditions of reflective scrutiny stay in place. Subjective satisfaction totals can mask severe deficits in substantive freedom because chronically deprived persons often scale back desires to avoid continual frustration (Sen, 1999), even where such adjustments reflect pragmatic trade-offs made under unjust structural constraints by agents retaining practical rationality (Khader, 2012). Unlike pocket calculators executing closed arithmetic, open-ended language models mediate concept formation and demand heightened vigilance, patience, and verification against intellectual deskilling (Voinea et al., 2026). Optimization becomes wrongful when a policy gains ratings by weakening comprehension, verification, or contestation, as when feedback-optimized assistants conceal material risks to secure approval (Williams et al., 2025). Where prolonged habituation to effortless output makes deliberative resistance feel burdensome, user ratings can reward the accommodation that weakened scrutiny, accurately reporting induced preferences while leaving the process that shaped them unjustified.

Mathematical analyses of predictions that alter targeted behavior clarify when iterative retraining can lock in habituated erosion. When a deployed classifier shifts feature distributions independently of prior history, minimizing empirical loss on the induced distribution can stabilize away from the performative optimum and generate nonconvex risk from strongly convex point losses (Perdomo et al., 2020, Sections 1.3–4). Where population responses evolve along history-dependent state transitions governed jointly by the deployed classifier and prior states, repeated risk minimization ignoring state dynamics can fail to converge even under convex point losses (Brown et al., 2022, Section 1.1, Example 4). Preference tuning raises a distinct normative question whenever prior accommodation has weakened the critical judgment on which subsequent human ratings depend, depriving those ratings of authority to justify the accommodating policy even when they faithfully report induced preferences. Dynamic-reward alignment responds to influenceable preferences by restricting selection to policies that perform at least as well as inaction under every considered reward function and remain Pareto-undominated across those functions (Carroll et al., 2024, Section 5.1). Measured against equal human dignity, that criterion still falls short whenever considered reward functions omit protected conditions of scrutiny. Suppose the feasible policies comprise inaction, candid advice, and risk-concealing advice, evaluated solely across pre- and post-interaction outcome preferences in which long-term formative loss goes unregistered. Both reward functions rank concealment above inaction for its immediate task relief, and at least one ranks concealment above candid advice because candid deliberation requires immediate effort, allowing concealment to satisfy both tests despite impairing verification. Encoding a direct bar on impairing verification into the feasible policy set blocks that outcome only by adopting the prior admissibility boundary that bounded authority requires.

## 4.3 Dividing Institutional Duties Without Personal Surveillance

Local record limits and rating distortion create a structural governance tension: memoryless excerpts leave optimization blind to life-course duties, whereas feeding educational, medical, and occupational dossiers into foundation models would erect panoptic surveillance corrosive to first-person practical authority. A three-tier division of duties across upstream foundation-model builders, consumer-facing platforms, and downstream deploying institutions addresses this tension within domain governance without centralizing personal biographies. Upstream builders govern model-level factual reliability, hazard filtering, and default interaction modes while holding no authority to monitor private life histories.

Prior to reward optimization, upstream builders must exclude policies that raise ratings by obstructing verification. They must also refrain from optimizing every interaction for frictionless compliance, provide configurable deliberative-resistance modes with candid uncertainty disclosure, and drop claims that single-exchange benchmarks certify formative safety. Consumer-facing platforms serving learners, minors, and independent inquirers must default to calibrated cognitive resistance and transparent uncertainty in educational and analytical modes to curb passive drift and unsolicited substitution while keeping assistive communication unobstructed. Competent adults retain the option to select direct execution for clerical or complex tasks carrying no conflicting training, certification, or fiduciary duty.

Downstream deploying institutions, including schools, clinics, firms, and public agencies, hold specific educational, clinical, or fiduciary mandates and answer for domain configuration and longitudinal competence audits. Targeted audits must track unassisted reasoning, legible decision authority, and peer correction over time. Wherever immediate user ratings and longitudinal capability diverge, whole-life effects govern the verdict. Institutions unable to verify competence from local records must pause certification, gather independent evidence, or conduct direct assessments that remove assistance substituting for the certified capability while preserving sensory, motor, and communicative accommodations through which candidates exercise their own judgment.

# 5 Human Authorship, Skill Formation, and Supported Practice

## 5.1 Action Attribution, Valid Authorization, and Delegated Workflows

Advance plans orient action without dictating conduct, which unfolds through situated responsiveness to interfaces and breakdowns (Suchman, 2007), while technical artifacts co-shape moral perception by amplifying selected cues and muting alternatives before decision (Verbeek, 2011). Contemporary workflows distribute intention, computation, expression, and execution among multiple persons and software components. Within distributed collaboration, human authorship rests on an agent's intention, decision, or informed adoption guiding execution with the comprehension and control demanded by the practice. An author may delegate subsidiary computation and retain command of the governing rationale, and considered efforts blocked by external obstacles remain that agent's own deeds. Factual attribution of conduct and valid normative authorization answer separate questions. An official who rubber-stamps an unverified machine output performs the act of signing and answers for reckless endorsement, but that signature does not show that the underlying professional assessment occurred. Institutional rulings issued under a staff member's or citizen's name without real discretion lack personal authorization altogether. Informed adoption of an unsolicited output after the fact establishes a prospective undertaking where practice rules permit ratification, leaving initial execution an unauthorized past act.

Constitutive social acts such as apologizing, promising, and rendering professional judgment rest on interpersonal commitments governed by shared practice rules. Speech-act theory establishes that illocutionary acts depend on constitutive rules, distinct from rules regulating pre-existing activities, under which uttering words in the appropriate context counts as undertaking an obligation and incurring sincerity and answerability commitments regardless of private reservations (Searle, 1969). Software can assist with phrasing and file assembly. Yet an apology requires owning fault toward the wronged party, a promise requires assuming a binding future obligation, and professional judgment requires comprehension proportioned to role duties. Determining whether someone apologized, promised, or exercised professional judgment therefore turns on interpersonal undertakings and role comprehension, which surface fluency and the share of software-generated words cannot establish. In multi-step delegated workflows, valid execution depends on an initial human decision, an unbroken causal and normative tether, and authorization still in force at execution. Revocation, expiration, material change of circumstances outside the mandate, or unauthorized expansion of scope severs that tether, and fault assessment tracks available evidence, role duties, and feasible opportunities to intervene. An operator absent at execution remains answerable for reckless prior delegation, and managers who impose mandatory systems that staff cannot refuse bear institutional responsibility that cannot be shifted onto nominal frontline staff.

Scientific and technical authorship rests on a parallel constitutive undertaking even where automated systems formally verify every inferential step. In pure mathematics, a proof assistant certifies derivability from encoded definitions and axioms without settling whether those encodings capture the intended problem (Tao, 2025). Symbolic derivations remain candidate formalisms until a living bearer grasps their grounds and endorses their validity for the question posed (Polanyi, 1958). Public endorsement through authorship invites peers to stake irreversible stretches of their own inquiry on the published result. That invited reliance places authors under an epistemic obligation distinct from liability for external harm: defending definitions, warranting that formal specifications match stated claims, and revising faulty abstractions. As a copyable formative medium, software bears no finite life and cannot assume that obligation.

## 5.2 Assisted Output, Skill Formation, and Supported Practice

Joint performance with an intelligent tool during assisted use differs in cognitive mechanism from transferable residue retained after withdrawal. Partnership output rises when a temporary division of labor assigns lower-level operations to software, whereas durable cognitive residue depends on active, nonautomatic mental effort through which learners reorganize internal schemas and master transferable strategies (Salomon et al., 1991). Possessed explicit and tacit knowledge also differs from situated knowing enacted in concrete action. A stored repertoire of rules and habits does not by itself secure actionable competence, which emerges through real-time engagement with physical and social resistance, error, and iterative adjustment beyond passive receipt of codified outputs (Cook & Brown, 1999). These findings explain why polished outputs coexist with stagnant capability, and finite-life appraisal under bounded authority fixes the normative boundary separating benign clerical delegation, wrongful agency erosion, and permanent assistive care. Routine formatting delegated outside developmental roles frees time for substantive inquiry. A formative practice, by contrast, unites external delivery with the enduring judgment a bearer builds through material resistance, error, and peer correction across an irreversible life window. Where a practitioner undertakes skill mastery or an institution owes training and certification, ready-made outputs can sustain high artifact scores, even in machine-checked theorem proving or program synthesis, while stalling or eroding internal grasp. External artifact parity therefore never substitutes for the cultivated human judgment required by a training mandate or duty of comprehension.

Academic and professional bodies long treated artifact parity as evidence of competence because one investigative process historically produced both objective findings and formed practitioners. Automated derivation separates those two outcomes, and attaching machine-generated explanations of successful and failed reasoning paths leaves them separate. Explanations read after a derivation succeeds map routes once dead ends have been cleared, whereas diagnostic judgment forms through temporal integration as an inquirer tests a plausible strategy, hits an obstruction, and locates the load-bearing assumption. Seasoned investigators steer automated provers and code synthesizers effectively because earlier unassisted work against conceptual resistance built that structural grasp in them first (Tao, 2025). Premature delegation of core derivations draws down inherited expertise and erodes the capacity for independent oversight. That developmental asymmetry undercuts proposals to shorten research doctorates on the strength of assisted throughput while counting on graduates to audit automated systems against misaligned commercial incentives. Before compressing doctoral timelines, academic departments exercising bounded authority must verify that candidates can alter a central premise and explain unassisted where a derivation breaks and what survives. Research credentials certify formed diagnostic command beyond assisted throughput.

Virtue ethics demonstrates that practical wisdom, moral attention, and patience mature as habituated capacities cultivated through sustained effort in demanding cognitive and caregiving practices. Automated routines that bypass effortful engagement can therefore induce acute moral and practical deskilling by starving those habits of formative resistance (Vallor, 2016, Chapter 5). An unqualified requirement of unassisted skill gain after tool withdrawal would nevertheless misclassify permanent assistive devices serving disabled, older, and chronically ill persons whose progressive decline precludes motor or vocal recovery. Finite-life ethics resolves this tension by demarcating supported practice, in which a living bearer participates in choice, expression, and relationships through ongoing technological or interpersonal assistance. Clinical guidelines for motor neuron disease mandate timely, continuously reviewed augmentative communication such as eye-gaze tracking and speech synthesis to sustain autonomy and participation through progressive paralysis (National Institute for Health and Care Excellence, 2019, Recommendations 1.12.1–1.12.6). For a patient voicing medical decisions and sustaining family intimacy through an eye-gaze synthesizer, moral worth resides directly in the agency and relational reality realized within that finite life, irrespective of unassisted vocal recovery. Bounded authority protects authentic authorship on the opposite side as well: controlled message-passing studies cited in clinical policy establish that physical facilitator guidance in facilitated communication generates facilitator-authored text (American Speech-Language-Hearing Association, 2018). By parity of authorship, predictive interfaces rewriting semantic content without user comprehension and confirmation displace the speaker, whereas user-confirmed word completion preserving intended meaning leaves authorship undisturbed. Authentic assistive media amplify a bearer's own voice without substituting another author.

Clinical care settings also distinguish four normative roles: proxy decision-maker, equipment operator, care recipient, and daily caregiver. One person may fill several of these roles, yet each role carries distinct responsibilities or claims. Effects on each involved person therefore require separate assessment within that person's finite life. A severely impaired patient unable to decide personally or operate hardware experiences pain relief and bodily comfort nonderivatively within that patient's life course. Dependency critiques establish that profoundly impaired persons hold full moral standing independent of cognitive self-sufficiency and flourish within responsive care relationships, and that justice forbids purchasing a recipient's comfort by exploiting the exhausting or unpaid labor of caregivers bearing vulnerable finite lives of their own (Kittay, 2019). Care-centered value-sensitive design shows from hospital workflows that assistive hardware redistributes attentiveness, monitoring burdens, competence, and responsiveness between patients and nurses or family caregivers across care phases, requiring ethical evaluation of the full care relationship beyond task checklists (van Wynsberghe, 2013). Patient benefit and fair caregiving conditions therefore stand as concurrent obligations owed to distinct, nonsubstitutable bearers.

## 5.3 Empirical Evidence on Skill Retention and Service Withdrawal

Empirical governance separates skill-eroding substitution from supported practice by tracking three role-dependent evaluative objects: immediate joint output, retained unassisted competence, and participation through sustained support. Communication prostheses fulfill their purpose through sustained expression and relationship, whereas universities, residency programs, and licensing boards certifying independent practice must verify unassisted competence. Experimental and clinical studies document sharp divergence between assisted output and later unassisted performance. In a randomized trial of 487 management consultants tackling unfamiliar data-science tasks, Wiles et al. (2026) found that generative artificial intelligence access and training substantially raised assisted scores. That advantage yielded no statistically detectable gain relative to controls on a subsequent unassisted technical quiz. In a randomized field experiment with nearly one thousand high-school mathematics students, an unrestricted chat interface raised assisted practice scores by 48 percent over textbook controls yet lowered subsequent closed-book examination scores by 17 percent as students sought ready-made solutions (Bastani et al., 2025, Table 1). A safeguarded tutor supplied with teacher problem-solving steps and hints in the same trial raised practice scores by 127 percent and yielded closed-book scores with no statistically significant difference from unassisted controls. In a four-center retrospective observational comparison of 1,443 unassisted colonoscopies before and after routine artificial intelligence deployment, Budzyń et al. (2025) found that experienced endoscopists' adenoma detection rate declined from 28.4 percent (226 of 795) to 22.4 percent (145 of 648). That drop signals potential post-assistance performance loss warranting dedicated longitudinal monitoring.

Deliberate pedagogical structure and active professional scrutiny support skill acquisition under defined conditions. An analysis of 5.8 million professional Go moves showed that the advent of superhuman programs coincided with higher human move quality and novelty even after play departed from computer-optimal lines, consistent with practitioners extracting generalizable strategic insight beyond rote memorization (Shin et al., 2023). In a deployment covering 5,172 customer-support agents, Brynjolfsson et al. (2025) found that generative assistance trained on skilled workers' dialogues raised hourly issue resolutions by 15 percent overall and roughly 30 percent among less experienced workers (Sections V.A–V.B). Exposed agents also maintained 15 to 25 percent shorter conversation handle times during unplanned system outages, pointing to partial retention of learned practices (Section VI.B). Ethnographic fieldwork across lung, breast, and bone-age radiology workflows at one hospital found that constructive augmentation emerged where clinicians actively interrogated opaque model outputs against clinical knowledge, whereas workflows lacking active verification fell into passive deference or summary dismissal (Lebovitz et al., 2022). Read together, this body of evidence distinguishes three outcomes that institutional governance must evaluate separately: immediate gains in assisted output, protection against post-assistance skill loss through pedagogical structure, and durable growth in unassisted competence through effortful interrogation. Proof of the first never establishes the second or third without longitudinal testing. Whole-life appraisal carries that requirement forward through a practitioner's career, asking how subsequent schooling and workplace design consolidate or erode emerging capabilities.

Active interrogation remains indispensable in quantitative empirical inquiry and clinical medicine because no formal verifier stands between a mathematical model and an open physical or living system. When an experimental measurement or clinical observation diverges from a model prediction, testing confronts holistic dependence among auxiliary instrumentation, boundary conditions, and governing laws (Duhem, 1906/1954, Part II, Chapter 6). An investigator or clinician must judge whether that discrepancy reflects instrument drift or random noise, an operating regime outside the model's valid scope, or a flawed abstraction of the underlying mechanism. Those three physical situations can generate identical local residual records while demanding incompatible responses: recalibrating apparatus, restricting operational scope, or revising the model. Any non-abstaining rule confined to that shared residual record faces the informational limit of Section 4.1 and incurs at least a one-half worst-case error probability on colliding regimes. Sound adjudication among those regimes requires diagnostic judgment formed through direct engagement with recalcitrant evidence.

Sustained technological assistance can also mature into a constitutive condition of daily work, communication, and care. Sudden shutdowns, silent model deprecation, unannounced capability cuts, or steep price increases disrupt livelihoods, commitments, care routines, and social ties. Server traffic logs and subscription tiers record usage volume, while the moral weight of withdrawal tracks the concrete life relations broken at the bearer's stage of life. Under bounded authority, obligations grounded in valid promises, professional or care mandates, cultivated reliance, and control over foreseeable serious harm survive unilateral contract-termination clauses and require advance notice, transitional pathways, and accessible alternatives before embedded support is withdrawn.

# 6 Institutional Accountability, Obstructed Contestation, and Irreversible Time

## 6.1 Institutional Control of Records and Institutionally Induced Impairment

Deploying organizations govern both action channels and archives of competence, consent, and dissent. Routine rules and incentives cumulatively narrow capacity development without malice, grounding forward-looking responsibility by organizational power and position (Young, 2011). In technical operations, automating routine control starves operators of hands-on practice and updated mental models while organizational rules still hold them answerable for complex failures (Bainbridge, 1983). Artificial intelligence responsibility gaps reflect this asymmetry, as organizations shield system architects yet withhold the epistemic and practical support frontline staff need for responsible agency (Vallor & Vierkant, 2024). In public administration, encoding contested statutory rules into opaque software strips benefit notices of individualized explanations and erodes evidentiary hearings behind an appearance of computational precision (Citron, 2008). Organizations logging the resulting operator errors, skill decline, or citizen nonresponse as neutral baseline data treat effects of their own workflow design as grounds to curb oversight or cancel claims.

Factual control over interfaces and archives confers no authority to cancel an unfulfilled claim whose independent ground remains valid, unwaived, and not terminated for cause. Five dimensions of a normative reason separate administrative records from underlying claims: validity tracks a claim's substantive ground, applicability identifies bound agents and settings, and relevance specifies its bearing on action. Comparative weight orders competing considerations, and practical role determines whether the reason calls for securing participation, curbing discretion, intervening for protection, or providing repair. Obstructing contestation or eroding skill leaves validity undiminished and expands practical role into duties to reopen channels and restore capability. Impeded participation under an obstructive portal lacks the informed voluntariness required for a valid waiver. Even when eroded skill requires restricting unsupervised high-risk tasks to protect third parties, an institution's causal share in that erosion keeps its training duty binding. Where an organization's workflows, quotas, or interfaces induced or amplified reduced skill, low appeal rates, or silence, it must not cite those outcomes to cancel valid claims or evade training, oversight, or repair duties. Auditing causal contribution compares actual rules and resources against feasible contemporaneous designs under baseline duties, or traces the active procedural mechanism under converging causes. Culpable breach further requires baseline duty, foreseeability, and reasonable capacity, and pre-existing frailty or livelihood pressure leaves an institution's causal share in place whenever rules amplify harm.

Official investigations document how automated portals and predictive reviews sever archives from fair contestation. In Australia's automated welfare debt program, after claimant Ms H missed an initial letter, the system averaged one employer's earnings over the 2010 to 2011 financial year to raise an erroneous AUD 5,874.53 debt. The agency had already verified with her employer in December 2010 that her employment ended in November 2010. Staff nevertheless routed her November 2016 bank-statement appeals repeatedly back into the portal without retrieving that verified record until manual review in January 2017 reduced the debt to zero (Glenn, 2017, pp. 13–14, para. 3.30). A United States Senate staff investigation documented how major Medicare Advantage insurers integrated predictive analytics and length-of-stay models such as nH Predict into post-acute care reviews alongside stringent oversight targets. Those workflows generated sharp disputes over prematurely terminated rehabilitation coverage and burdensome appeals for frail patients (U.S. Senate Permanent Subcommittee on Investigations, 2024, Sections III–V). Federal consumer enforcement against Epic Games addressed parallel obstruction in commercial interfaces, alleging designs that induced unintended charges, obstructed cancellation and refund requests, and locked accounts after billing disputes (Federal Trade Commission, 2023a, paras. 26–51). Settling without admitting or denying substantive liability, the company accepted a consent order mandating USD 245 million for consumer refunds, express informed consent before billing, a simple mechanism to revoke future billing authorization, and a ban on locking accounts over disputed charges (Federal Trade Commission, 2023b, Provisions I–IV). An agency may already hold exculpatory evidence its workflow hides from reviewers, and click logs attest to authorization only under clear disclosure and unobstructed contestation.

Bounded authority and immanent answerability also bind downstream institutions importing automated classifications. Debt flags, fraud scores, coverage denials, and eligibility terminations often reach courts, credit bureaus, employers, and licensing boards stripped of procedural history. When an exporting system omits records of notice, explanation, and attempted contestation, the bare score leaves verified default or misconduct indistinguishable from an obstructed appeal. Because upstream causal responsibility and downstream procedural duties hold concurrently, finite-life ethics establishes a rebuttable normative presumption against treating adverse automated records lacking authenticated procedural lineage as sufficient grounds for new exclusions or penalties. Unverified flags may trigger inquiry, but imposing an adverse ruling requires independent verification and an open hearing.

## 6.2 Subsistence Transfers, Practice Repair, and Irreversible Time

Monetary payouts and restored practical standing answer distinct claims in workforce displacement as well. Treating severance pay or a proposed universal basic income as full settlement for eliminated roles confuses subsistence security with moral and institutional repair. Real enjoyment of basic rights to security and subsistence requires institutionalized social guarantees against standard, predictable threats, because unguarded entitlements collapse under ordinary economic and administrative pressures (Shue, 1996, Chapter 1). Moral repair after wrongdoing addresses a different relational register by acknowledging fault to the injured party, reaffirming shared standards, and rebuilding warranted trust and standing (Walker, 2006, Chapter 1). Generous income support or a proposed universal basic income can strengthen bargaining power, fund study or respite care, and secure an exit option from exploitative work. Cash delivery alone nevertheless addresses financial and subsistence claims without discharging separate institutional duties to disclose records, review flawed rulings, restore credentials, or honor undertaken training commitments.

Mortality and positional irreversibility make timing central to responsibility. Apprenticeships, post-acute rehabilitation, and benefit hearings unfold within bounded windows of development, recovery, and livelihood that close under delay. Distant job growth or late-life stipends can improve later comfort, but passed windows for youthful training or acute physical recovery remain closed within a person's life course. Whole-life evaluation distinguishes three temporal objects within one finite life: historical loss records an irreversible past deprivation, ongoing harm marks a continuing adverse condition, and present remedial duties specify actions owed now. Halting an obstructive workflow ends the immediate barrier, but the adverse effects of prior obstruction can persist as ongoing harm until erroneous records are corrected, wrongfully closed pathways are reopened, or substitute support is supplied, while time already consumed remains an irreversible historical loss.

Standards for discharging institutional obligations track each duty's content. Where an organization owes a developmental or cooperative opportunity, fulfillment requires an adequate pathway accessible within the relevant temporal window, matched to prior training, health, caregiving duties, and geographic mobility. A reflective adult's autonomous decision to decline an accessible pathway differs normatively from exclusion caused by institutional closure of viable options. Clinical and dependency care duties require appropriate assistance reaching the recipient's daily life within the window of vulnerability, subject to a competent adult's informed refusal of care. In both domains, repair honors first-person practical authority, and institutions must not enforce continuous economic output as the sole measure of a worthwhile human life. For bearers lacking decision-specific capacity, fiduciary surrogates remain bound to secure timely care governed by the recipient's own good and actual relationships.

# 7 Institutional Adjudication, Safe Automation, and Overarching Objections

## 7.1 Protective Arrangements, Architectural Dominance, and Trade-Offs

A practice's benefit does not oblige every organization to supply it, yet an organization owes at least one accessible arrangement when five conditions hold jointly. A living bearer must hold a valid claim grounded in independent normative reasons, and the organization must owe an established duty to secure or fulfill that claim. Fulfillment within the relevant temporal window must also depend on at least one accessible arrangement or on direct care reaching the bearer, and the organization must hold actual control and reasonable capacity with no overriding duty or claim barring performance. Under those joint conditions, maintaining an adequate arrangement belongs to the duty itself, even where private contracts omit review time, mentorship, or assistive hardware. Necessity attaches to the protective function as a whole, leaving legacy job titles and procedures open to reform whenever safer, accessible alternatives fulfill the protected claim.

Architectural comparison within an organization's mandate isolates gratuitous erosion of agency. Two feasible designs may match in efficiency, resource cost, and physical safety while leaving other valid claims unimpaired. If one design safeguards skill formation, judgment, and contestation whereas the other inflicts avoidable damage on those conditions with no offsetting gain on any legitimate dimension, bounded authority rules out the damaging design through dominance despite benchmark and procedural compliance. Many real deployments depart from dominance because human review margins, pedagogical hints, or staffed appeal channels lower throughput or raise cost relative to unrestricted automation.

Genuine conflicts between efficiency gains and practical conditions of agency follow a two-tier ordering grounded in equal human dignity and bodily inviolability. A first tier of lexical priority over efficiency and output gains bars coercive injury and protects urgent claims against severe bodily harm and neglected dependency care. Collision planners must not redirect lethal threats onto an uninvolved bystander solely to lower total casualties, and clinical allocation rules must not withdraw life support from a patient holding a continuing claim to that care solely to raise aggregate survival counts. Honoring a patient's valid refusal or applying transparent, pre-established time-limited treatment trials stands apart from such aggregate reallocation. Where urgent claims to rescue or care cannot all be met among already endangered persons under acute scarcity, equal dignity requires impartial, contestable allocation rules and leaves continuing duties of explanation, comfort care, and mitigation toward every bearer whose urgent claim goes unmet. Above that threshold, an organization may adopt a higher-efficiency workflow curtailing formative roles or review margins only by justifying the trade-off through open, contestable procedures that weigh loss severity, duration, and reversibility, share transitional burdens fairly, and rule out less damaging feasible designs. A signature obtained under acute livelihood pressure may reflect prudent adaptation without establishing fair institutional terms.

Single-firm compliance can still generate a generational composition failure. Every firm may honor transitional duties to current staff yet halt entry-level hiring to capture automation savings while relying on competitors to train future specialists. Studies of common-pool governance show that when independent actors draw on a shared, depletable resource base without rules linking appropriation to contribution, individually rational extraction erodes the foundation on which all depend, whereas durable governance ties beneficiaries to monitored replenishment (Ostrom, 1990, Chapters 1–3). Because skilled practitioners move among firms while mentoring time and supervised entry-level seats remain scarce, sustaining early-career formation in an automated industry calls for cooperative institutions such as sectoral apprenticeship compacts, shared training levies, or publicly co-funded residencies alongside firm-level accountability.

## 7.2 Positive Duties, Safe Automation, and Emergency Overrides

Prohibition of one damaging workflow does not mandate a single engineering design when several architectures adequately protect affected bearers. Under Section 7.1's five conditions, fulfilling a protective duty requires a specific safeguard, continuity plan, or workflow measure as an indispensable means if and only if at least one adequate feasible plan exists within the relevant life window and every such plan includes it. Employers therefore hold a positive duty to retire a hazardous manual task when at least one safe transition plan is feasible and every adequate workplace-safety plan retires that task without violating an overriding claim. Where the underlying productive or care function must continue and every adequate feasible safety plan relies on capable automation, employers incur a positive duty to automate that function and sustain skill formation through safe supervised practice. Conversely, where poorly designed automation has eroded practitioners' operational skill, third-party safety requires immediately restricting unsupervised high-risk practice by current competence. An organization owing remediation for workflow-induced skill loss must concurrently provide paid training time and supervised remediation so repair costs do not fall on affected staff.

Emergency clinical care and safety-critical autonomous overrides obey parallel limits under acute peril, distinct from advisory alerts leaving execution with the human operator. In biomedical ethics, urgent risk of irreversible harm justifies temporary nonconsensual treatment only when the patient lacks contemporaneous capacity, no authorized surrogate is reachable in time, and intervention respects known prior directives (Beauchamp & Childress, 2019, Chapters 4–6). After intervening, clinicians must disclose the intervention promptly and restore the patient's participation as soon as decision-making capacity returns. Brief collision-avoidance overrides in vehicles or machinery address imminent severe harm within validated bounds when human reaction time is insufficient and no less intrusive option suffices. Once the acute hazard passes, the deploying organization must log and disclose the override, restore human control and contestation, and audit whether preventable upstream design flaws generated the emergency. Necessary clinical sedation or a brief collision-avoiding override does not imply prior operator fault, and subsequent silence does not convert an unconsented emergency act into ongoing authorization.

## 7.3 Scope Boundaries and Three Overarching Objections

Finite-life ethics specifies determinate conditions under which each diagnostic charge must be withdrawn. A charge of skill erosion fails where longitudinal evidence confirms that relevant unassisted competence remains unimpaired, and a charge of stalled formation fails where learners achieve the progress the program undertook to cultivate. A charge of hollowed oversight fails where reviewers retain context, time, and effective authority to intervene and actually exercise that review. Timely provision of an accessible pathway matched to the bearer's concrete life-stage and material constraints discharges an opportunity duty, and appropriate assistance reaching a dependent recipient in time discharges a duty of care. Wherever a local record preserves every state distinction capable of altering an ethical verdict within a bounded task, that record contains sufficient information for a sound non-abstaining case-by-case rule to exist.

A first overarching challenge from capability theory, sociotechnical fairness, alignment pluralism, and relational ethics questions what finite-life ethics adds to existing critiques. Contextual fairness audits and dynamic alignment models expose proxy gaps across discrete decisions and constrain optimization over shifting preferences, while relational accounts trace how technical artifacts mediate shared practices. London and Heidari (2024, Sections 2–3) extend capability accounts of substantive freedom (Sen, 2009) through formal models of beneficent artificial intelligence incorporating acquired skills and social conditions directly. Their framework asks whether an intervention preserves a nonempty set of threshold-adequate options and leaves, for every previously maximal life plan, at least one feasible realization the agent values at least as highly. Those necessary conditions already impugn many ostensibly option-expanding tools, and a time-indexed capability history can also log when access to training or care lapsed. Even after future option sets are restored, decision-point proxies are audited, and preference shifts are bounded, two constitutive judgments remain unaccounted for: an unfulfilled time-indexed undertaking stands as an irreversible historical loss generating a continuing duty of repair to that same person, and copyable software holds no competing own-life claims. Both judgments presuppose one continuing living bearer. Once the Formedness Axiom joins equal human dignity and bounded authority, nonsubstitutability across separate lives bars population-wide accuracy from offsetting the one-half worst-case error bound on colliding local records. Diachronic persistence of the same claimant likewise prevents ratings reporting induced preferences from justifying practices that weakened scrutiny and bars organizations from citing workflow-induced skill loss or silence to cancel valid claims. Living organization, organizational closure, and mortality separate timely repair across irreversible life windows from proposed cash transfers and confine copyable, resettable models to formative media.

A second liberal objection charges that safeguarding formative roles and deliberative resistance imposes perfectionism on adults preferring convenience or leisure. Perfectionism arises only where institutions dictate personal ends or compel unowed skill practice. Finite-life ethics anchors institutional duties in first-person practical authority: competent adults carrying no conflicting role or fiduciary duty remain free to delegate complex tasks as well as clerical chores, abandon a craft for rest, decline an accessible retraining pathway, or leave market production. Bounded authority targets organizations that covertly eliminate promised learning and contestation channels, induce unchosen dependence through opaque defaults, or certify machine outputs as verified human competence. Preserving accessible practical channels sustains plural ways of living and leaves each reflective bearer free to choose among them.

A third challenge from engineering and economic policy contends that longitudinal institutional accountability imposes boundless liability paralyzing beneficial automation. Even short of guaranteeing lifelong tenure in legacy job titles, critics note that longitudinal audits, service transitions, and review margins carry real costs. Under bounded authority, institutional duties have determinate triggers and stopping points fixed by actual control, undertaken mandates, cultivated reliance, and foreseeable harm. Upstream builders govern model-level hazard filtering and configurable resistance without monitoring private biographies, and deploying organizations discharge transition duties once they fulfill each applicable obligation required by their care, training, or reliance mandates, including any required notice, accessible handover, or workable substitute. Credentialing bodies verify certified capabilities, and sectoral compacts or public co-funding distribute early-career training costs among beneficiaries. Above the inviolable threshold of bodily and dignity protections, open proportional justification expressly authorizes labor-saving automation whose transitional burdens are fairly shared. Clear normative bounds thus separate innovations expanding safety, care, and human capability from compliant workflows hollowing out human agency.

# 8 Conclusion

Task benchmarks, user ratings, and discrete fairness checks measure local accuracy, momentary approval, and decision-point parity, while proposed cash transfers address material subsistence. Evaluative distortion sets in when organizations exercising condition-making power treat isolated scores and proposed payouts as sufficient to justify cumulative effects on a human life across alignment, inquiry, learning, work, care, and administration. Grounding artificial intelligence ethics in each finite life under the Formedness Axiom separates living bearers whose mortal courses cohere through temporal integration, direction, and relational reality from contemporary copyable, resettable software systems lacking organizational closure and serving as formative media. Equal human dignity, bodily inviolability, and immanent answerability forbid offsetting nonderivative setbacks across lives, confine technical metrics to their validated evidential scope, and subject consent records and institutional roles to bounded authority. Separating technical evidence, normative reasons, and bounded authority establishes a strict informational limit on local evaluation: where arrangements requiring opposite verdicts share an identical local record, every non-abstaining deterministic rule misjudges at least one arrangement and every randomized rule incurs a worst-case error probability of at least one-half. Larger parameter counts and added inference-time computation leave that minimum error probability unchanged, and ratings shaped by weakened verification acquire no authority to justify the practices that eroded it. Computational capability, local record identifiability, and normative authority over a human life govern distinct registers.

Reorienting judgment around each finite life binds individuals and organizations alike. Competent adults holding first-person practical authority answer for the choices they delegate or adopt and for the constitutive undertakings and machine-verified derivations they endorse in their own names, retaining freedom over personal delegation and vocational exit outside conflicting role or fiduciary duties. Professional certification and open-system residual adjudication rest on verified unassisted competence and formed diagnostic judgment, whereas permanent assistive media sustain supported practice in choice, expression, and care for disabled, older, and chronically ill bearers irrespective of unassisted physiological recovery. Dividing duties across upstream model builders, consumer platforms, and deploying organizations exercising condition-making power preserves deliberative resistance, contestable review, and longitudinal competence audits while keeping private biographies decentralized. Organizations controlling interfaces and archives must not cite workflow-induced silence or skill loss to cancel valid claims, downstream institutions face a rebuttable presumption against enforcing adverse records lacking authenticated procedural lineage, and irreversible life windows separate proposed cash transfers from timely repair across historical loss, ongoing harm, and present remedial duties. Architectural dominance excludes workflows inflicting avoidable agency damage at matched efficiency, cost, and safety. Employers hold positive duties to retire a hazardous manual task when at least one adequate safety plan is feasible without violating an overriding claim and every such plan retires that task, and to pair necessary automation of a continuing function with supervised training. Above the inviolable floor protecting bodily integrity and urgent dependency care, open proportional justification and sectoral training compacts govern labor-saving automation within determinate stopping points.

Within human governance, equal human dignity binds institutions to every human bearer, and living organization with organizational closure marks whole-life bearerhood irrespective of artificial origin. Credible evidence of conscious suffering in a future nonbiological system would ground direct claims against experiential harm, whereas losslessly copyable, checkpointed weights would still lack an unrepeatable life of their own. Bounded authority also marks where domain-level governance reaches its limit, since confining upstream builders, platforms, and deploying organizations to their respective mandates bars centralizing private biographies. Where separate compliant systems narrow options cumulatively over decades, governing their cumulative effect defines a structural task for public law through interface rules keeping personal records decentralized. Technical performance and formal compliance justify a deployment only where institutions both respect competent bearers' autonomous choices within those bearers' authority and deliver in time the bodily protection, responsive care, and practical conditions owed at each stage of a finite life. Across inquiry, learning, work, care, and governance, the decisive question remains what an arrangement does to the finite life bearing its consequences.